\documentclass{l4dc2027}

\title[FAIL-MPC]{Failure-Aware Model Predictive Control\\
Using State-Control Invariant Sets}
\usepackage{times}

\author{%
 \Name{Ahmad Amine} \Email{aminea@engineering.upenn.edu}\\
 \Name{Milan Manoj} \Email{milanmnj@engineering.upenn.edu}\\
 \addr Department of Electrical and Systems Engineering, University of Pennsylvania, Philadelphia, PA 19104.
 \AND
  \Name{Nick-Marios T. Kokolakis} \Email{nmkoko@engineering.upenn.edu}\\
 \addr Department of Mechanical Engineering and Applied Mechanics, University of Pennsylvania, Philadelphia, PA 19104.
 \AND
 \Name{Truong X. Nghiem} \Email{truong.nghiem@ucf.edu}\\
 \addr Department of Electrical and Computer Engineering, University of Central Florida, Orlando, FL 32816.
 \AND
 \Name{Ugo Rosolia} \Email{ugo.rosolia@gmail.com}\\
 \addr Lyric, Italia 152 Catania Italy.
 \AND
 \Name{Rahul Mangharam} \Email{rahulm@engineering.upenn.edu}\\
 \addr Department of Electrical and Systems Engineering, University of Pennsylvania, Philadelphia, PA 19104.%
}

\usepackage{wrapfig}
\usepackage{booktabs}
\usepackage{enumerate}
\newcommand{\Zp}{\mathbb{Z}^{+}}
\newcommand{\Znp}{\overline{\mathbb{Z}}_{+}}

\newcommand{\norm}[1]{\left\lVert#1\right\rVert}
\newcommand{\R}{\mathbb{R}}
\newcommand{\interior}[1]{\operatorname{Int}(#1)}

\newtheorem{assumption}{Assumption}
\newtheorem{problem}{Problem}

\newcommand{\QED}{\ensuremath{\square}}
\newif\iflocalbound
\localboundfalse
\makeatletter
\newcommand{\tightlists}{\def\@listi{\leftmargin\leftmargini\topsep 3pt plus 1pt\parsep 0pt\itemsep 1pt plus 1pt}\let\@listI\@listi}
\AtBeginEnvironment{lemma}{\tightlists}\AtBeginEnvironment{proposition}{\tightlists}\AtBeginEnvironment{theorem}{\tightlists}\AtBeginEnvironment{problem}{\tightlists}
\makeatother
\allowdisplaybreaks

\begin{document}
\maketitle

\begin{abstract}
In this paper, we address the problem of learning invariant sets with model predictive control (MPC) when the dynamics are unknown. We formulate MPC in the joint state-control space and show that constraining the predicted state-control pairs to the maximal state-control invariant set is equivalent to state-space MPC with a terminal maximal control invariant set. We then show that imposing this constraint at every time step ensures safety under any nominal model. Building on this property, we develop FAIL-MPC, which pairs state-control MPC with Failure-Aware Iterative Learning (FAIL) for deterministic linear time-invariant systems with polytopic constraints, so that the constraint set is updated whenever the controller violates the constraints. We prove that FAIL-MPC does not repeat a learned failure, never excludes an admissible invariance-preserving pair, and satisfies the constraints for every nominal model once the learned set is state-control invariant. Numerical experiments on a double integrator validate the proposed approach.

\end{abstract}


\section{Introduction}\label{sec:intro}

Safety-critical control systems require the state and the control input to satisfy their constraints at all times. In model predictive control (MPC), a terminal constraint on a control invariant set ensures recursive feasibility~\citep{mayne2000constrained}. The largest such set is the maximal control invariant (MCI) set~\citep{blanchini1999set}. Classical algorithms compute the MCI set with the one-step predecessor operator~\citep{borrelli2017predictive}. Data-driven methods compute invariant sets from trajectories~\citep{chen2018data,KASHANI2025112010}. \citet{gondhalekar2009controlled} constrain an earlier predicted state in place of the terminal state. \citet{gondhalekar2010least} extend this design and obtain a controller domain equal to the MCI set. Nevertheless, an invariant set contains states only. When the prediction model is inaccurate, an input that keeps the predicted state in this set may drive the state of the system out of it.

Soft constraints recover the feasibility of MPC under model mismatch and allow constraint violations in return~\citep{kerrigan2000soft,zeilinger2014soft,wabersich2021soft}. Learning-based MPC improves the prediction model from data~\citep{hewing2020learning}. \citet{aswani2013provably} decouple safety from performance with a nominal model and a bound on its uncertainty. Predictive safety filters modify the inputs of a learning-based controller to keep the state in a safe set~\citep{wabersich2021predictive,wabersich2023data,hsu2024safety}. Learning MPC for iterative tasks builds its terminal set from the trajectories of previous iterations~\citep{rosolia2018learning,rosolia2022robust,zang2025sitlmpc}. \citet{bujarbaruah2020learning} learn unknown state constraints over iterations for a known linear model. Nevertheless, the safety guarantees of these methods rely on a bound on the model error or on trajectories that satisfy the constraints.

Recent work considers sets in the joint state-control space, which retain the inputs that preserve invariance. \citet{heim2019beyond} characterize robustness with viable sets of state-control pairs. \citet{heim2020learnable} and \citet{massiani2021exploration} study how to learn such sets from data. State-action control barrier functions define safety over state-control pairs~\citep{he2023sacbf}. In reinforcement learning and imitation learning, failures shape rewards and policies~\citep{shiarlis2016inverse,esteban2018learning}. The Failure-Aware Iterative Learning (FAIL) algorithm of~\citet{amine2026fail} learns an outer approximation of the maximal state-control invariant (MSCI) set from failing trajectories. However, the authors do not discuss how to use FAIL with a model-based controller such as MPC. To the best of our knowledge, an MPC controller that learns the invariance-preserving state-control pairs from failures and satisfies the constraints for any nominal model is absent from the literature.

The contributions of this paper are threefold. First, we formulate MPC in the joint state-control space and show that MPC with a terminal maximal state-control invariant (MSCI) set is equivalent to state-space MPC with a terminal maximal control invariant (MCI) set. Second, we show that constraining the state-control pairs to the MSCI set at every time step retains the feasible domain and ensures safety under any nominal model. Third, we combine this controller with the Failure-Aware Iterative Learning (FAIL) algorithm of~\citet{amine2026fail} and show that the resulting controller, FAIL-MPC, never excludes an admissible invariance-preserving pair, does not repeat a learned failure, and satisfies the constraints for all time once the learned set is state-control invariant.

The rest of this paper is organized as follows. Section~\ref{sec:problem} formulates the failure-aware MPC problem. Section~\ref{sec:mpc} formulates MPC in the state-control space. Section~\ref{sec:learning} addresses model mismatch and presents FAIL-MPC. Section~\ref{sec:results} provides numerical validation. All proofs are given in the appendix.

\paragraph*{Notation}
We denote by $\Zp$ and $\Znp$ the sets of positive and non-negative integers, respectively. For a set $S\subseteq\R^n$, $\interior{S}$ denotes its interior. We use $\triangleq$ for definitional equalities and $\norm{\cdot}$ for the Euclidean norm. We use $(C)_j\in \mathbb{R}^{1 \times m}$ to denote the $j$th row of a matrix $C \in \mathbb{R}^{n\times m}$.

\section{Problem Formulation}\label{sec:problem}


\subsection{System and constraints}

Consider the discrete-time controlled nonlinear time-invariant dynamical system given by
\begin{align}
\label{eq:dyn}
x(k+1)=f(x(k), u(k)), \quad x(0) = x_0, \quad\forall k\in\Znp,
\end{align}
where, for every $ k \in \Znp \triangleq \{0, 1,2, \ldots\}$, $x(k)\in\mathbb{R}^{n_x}$ is the state and $u(k)\in\mathbb{R}^{n_u}$ is the control input.
The mapping $f : \mathbb{R}^{n_x} \times \mathbb{R}^{n_u} \to \mathbb{R}^{n_x}$ is Lipschitz continuous with $f(0,0) = 0$. The state is constrained to a compact set $\mathcal{X}\subset\mathbb{R}^{n_x}$ with $0 \in \interior{\mathcal X}$, and the control input is constrained to a compact set $\mathcal{U}(x)\subseteq \mathbb{R}^{n_u}$, which depends on the state $x \in \mathbb{R}^{n_x}$, and satisfies $0 \in \mathcal{U}(0)$.

Let $\mathcal{X}_f \subset \mathcal{X} $ be a set of \textit{target states} and assume that $\mathcal{X}_f$ is a \textit{control invariant set}~\citep{blanchini1999set} with respect to \eqref{eq:dyn} and the admissible control inputs $\mathcal{U}(x)$, that is, for every $x \in \mathcal{X}_f$, there exists $u \in \mathcal{U}(x)$ such that $f(x,u) \in \mathcal{X}_f$. A control invariant set is said to be \textit{safe}. The \textit{maximal control invariant} (MCI) set $\mathcal X_\infty\subseteq\mathcal X$ is the control invariant set that contains every control invariant subset of $\mathcal X$~\citep{blanchini1999set}. Ideally, the target set $\mathcal{X}_f$ should be $\mathcal X_\infty$. At a state $x \in \mathcal{X}_\infty$, an admissible control input that induces a next state in $\mathcal{X}_\infty$ is a \textit{safe control input}.

\subsection{Control objective and model predictive control}\label{subsec:objective}

We consider the problem of regulating system~\eqref{eq:dyn} to the origin. To evaluate its performance, we define, for every $x_0 \in \mathbb{R}^{n_x}$ and control input $u(k),\ k \in \Znp$, the performance measure
\begin{equation} \label{eq:performance}
    J\bigl(x_0,u(\cdot) \bigr) \triangleq \sum_{k=0}^{\infty} q\bigl(x(k),u(k)\bigr),
\end{equation}
where $q: \mathbb{R}^{n_x} \times \mathbb{R}^{n_u}\rightarrow \mathbb{R} $ is a continuous stage cost with $q(0,0)=0$ and $q(x,u)>0$ for $x\neq0$.

We assume full state feedback. The goal is the synthesis of an admissible feedback control law $u^\star: \mathcal{X} \rightarrow \R^{n_u}$ with $u^\star(x)\in\mathcal U(x)$ for all $x\in\mathcal X$ that renders $\mathcal{X}_f$ control invariant, drives the state to the origin for every $x_0 \in \mathcal{X}_f$, and minimizes \eqref{eq:performance}. This problem can be cast as the \textit{constrained infinite horizon optimal control problem}
\begin{subequations}
\label{equation/infiniteOCP}
\begin{align}
    V(x_0) \triangleq  & \min_{u(\cdot) \in \mathcal{F}(x_0)}  J\bigl(x_0,u(\cdot)\bigr)
    \label{equation/problem0} \\
    \text {subject to} \quad & x(k+1)= f\bigl(x(k), u(k)\bigr), \quad k \in \Znp \\
    & x(0) =  x_0 \in \mathcal{X}_f,\\
    &x(k) \in \mathcal{X},\quad u(k) \in \mathcal{U}(x(k)),\quad  k \in \Znp, \label{equation/infiniteOCP:constraints}
\end{align}
\end{subequations}
where $\mathcal{F}(x_0)$ denotes the set of \textit{admissible feedback stabilizing controllers}, which is assumed to be nonempty and defined as
$\mathcal{F}(x_0) \triangleq  \bigl\{ u: \mathcal{X} \rightarrow \R^{n_u}: u(x)\in\mathcal U(x),\ x\in\mathcal X,$ $x(\cdot)$ given by \eqref{eq:dyn} satisfies $x(k) \in \mathcal{X},\ k \in \Znp, \lim _{k \rightarrow \infty} x (k) = 0,$ and $J\bigl(x_0,u(\cdot)\bigr)< \infty \bigr\}$.

Problem~\eqref{equation/infiniteOCP} involves an optimization over infinite-dimensional function spaces. Since $V$ is the optimal cost-to-go and $\mathcal X_f$ is control invariant, following~\citet[Ch.~2]{rawlings2017model}, we can consider a \textit{constrained finite horizon optimal control problem} (FTOCP) given, at time $t \in \Znp$, by
\begin{subequations}\label{eq:state-mpc}
\begin{align}
 V_H^{\mathcal X_f}(x(t))\triangleq{} &\min_{u_{\cdot \mid t}} \left[ \sum_{k=t}^{t+H-1} q(x_{k \mid t}, u_{k \mid t})+V(x_{t+H \mid t}) \right]\label{eq:state-mpc-cost}\\
 \text {subject to} \quad & x_{k+1 \mid t}= f\bigl(x_{k \mid t}, u_{k \mid t}\bigr), \quad k \in\{t, \ldots, t+H-1\} \label{eq:state-mpc-dynamics}\\
 &x_{t\mid t}=x(t),\label{eq:state-mpc-initial}\\
 &x_{k\mid t}\in\mathcal X,\; u_{k\mid t}\in\mathcal U(x_{k\mid t}) \quad k \in\{t, \ldots, t+H-1\},\label{eq:state-mpc-stage}\\
 &x_{t+H\mid t}\in\mathcal X_f,\label{eq:state-mpc-terminal}
\end{align}
\end{subequations}
where $H\in\Zp$ is the prediction horizon, $x_{k \mid t}$ and $u_{k \mid t}$ denote the predicted value of state $x(k)$ and input $u(k)$ given a measurement $x(t)$, $u_{\cdot \mid t} \triangleq [u_{t \mid t}, u_{t+1 \mid t}, \ldots, u_{t+H-1 \mid t} ]$ denotes the predicted control sequence, and $V_H^{\mathcal X_f}(x(t))$ denotes the optimal cost for the initial state $x(t)$ and the terminal set $\mathcal X_f$. When $\mathcal X_f=\mathcal X_\infty$, the FTOCP~\eqref{eq:state-mpc} recovers the optimal cost of~\eqref{equation/infiniteOCP} by the principle of optimality~\citep[Ch.~2]{rawlings2017model}. We refer to~\eqref{eq:state-mpc} as a \textit{state-space FTOCP}, since its constraints~\eqref{eq:state-mpc-stage} and~\eqref{eq:state-mpc-terminal} are imposed on the predicted states. For every $x\in\mathcal X$, we denote by $J_H(x,u_{\cdot\mid t})$ the cost in~\eqref{eq:state-mpc-cost}, by $\mathcal F_H^{\mathcal X_f}(x)\subseteq(\R^{n_u})^H$ the set of \textit{feasible input sequences} of~\eqref{eq:state-mpc} with $x(t)=x$, by $\mathcal F_H^{\mathcal X_f\star}(x)$ the set of \textit{minimizers}, and by $\mathcal D_H^{\mathcal X_f}\triangleq\{x\in\mathcal X:\mathcal F_H^{\mathcal X_f}(x)\neq\varnothing\}$ the \textit{feasible domain}.


Let ${u}^{\star}_{\cdot \mid t}\in\mathcal F_H^{\mathcal X_f\star}(x(t))$ denote a minimizer of the FTOCP \eqref{eq:state-mpc}. Given a state $x(t) \in \mathcal D_H^{\mathcal X_f}$, we apply the first component ${u}^{\star}_{t \mid t}$ of ${u}^{\star}_{\cdot \mid t}$ to the system~\eqref{eq:dyn} and solve \eqref{eq:state-mpc} again at time $t+1$ from the observed state $x(t+1)$, which yields a receding-horizon control strategy.

\subsection{Failure-aware model predictive control problem}\label{subsec:problem-statement}

As detailed by \citet{rawlings2017model}, optimality and safety of the model-based controller derived from \eqref{eq:state-mpc} rely on knowing the dynamics $f$. In practice, $f$ is unknown and a Lipschitz continuous nominal model $\hat f:\R^{n_x}\times\R^{n_u}\to\R^{n_x}$ is used in place of $f$ in~\eqref{eq:state-mpc-dynamics}. Since $\hat f\neq f$ in general, a set that is control invariant with respect to $\hat f$ need not be control invariant with respect to $f$, and a feasible input may yield a next state of~\eqref{eq:dyn} outside $\mathcal X$. We denote this as a \textit{failure} and recall from~\citet{amine2026fail} the notion of a \textit{one-step failing state-input pair}.
\begin{definition}[One-step failing state-input pair~{\citep{amine2026fail}}]\label{def:one-step-failure}
Consider system~\eqref{eq:dyn} with state and input constraints $\mathcal X$ and $\mathcal U(x)$ for all $x\in\R^{n_x}$. A state-input pair $(x,u)$ with $x\in\mathcal X$ and $u\in\mathcal U(x)$ is called a \textit{one-step failing state-input pair} if $f(x,u)\notin\mathcal X$.\hfill\QED
\end{definition}
A finite-length trajectory of~\eqref{eq:dyn} is a \textit{failing trajectory} if the last state-input pair is the unique one-step failing state-input pair~\citep{amine2026fail}. Preventing the recurrence of a failure requires excluding the state-control pair rather than the state as other control inputs at that state may preserve invariance. At the same time, safe control inputs should not be excluded. Since $f$ is unknown, the safe control inputs have to be learned from data. We consider an iterative setting in which the controller regulates the system from a given initial state $x_0\in\mathcal X$, and the task is repeated after every failure. As in~\citet{amine2026fail}, learning from failures requires that failures be permissible.
\begin{assumption}[Permissible failure~{\citep{amine2026fail}}]\label{assumption:permissible-failure}
The controller is permitted to generate failing trajectories. Upon failure, the system is reset to a feasible initial state $x_0$.\hfill\QED
\end{assumption}

We now state the \textit{failure-aware MPC} problem.
\begin{problem}[Failure-aware model predictive control]\label{prob:main}
Consider system~\eqref{eq:dyn} with state constraints $\mathcal X$ and input constraints $\mathcal U(x)$, and let Assumption~\ref{assumption:permissible-failure} hold. Assume that $f$ and $\mathcal X_\infty$ are unknown and that a nominal model $\hat f$ is available. Given finite-length trajectories of~\eqref{eq:dyn}, including failing trajectories, design an iterative controller and a rule for updating $\mathcal X$ and $\mathcal U(x)$ such that
\begin{enumerate}[(i)]
 \item an observed one-step failing state-input pair does not recur,
 \item no safe control inputs are excluded from $\mathcal U(x)$, and
 \item after finitely many iterations, $x(k)\in\mathcal X$ and $u(k)\in\mathcal U(x(k))$ for all $k\in\Znp$, for any $\hat f$.\hfill\QED
\end{enumerate}
\end{problem}
\section{Model Predictive Control in the State-Control Space}\label{sec:mpc}

The objectives of Problem~\ref{prob:main} involve the state-control space rather than the state space. Following~\citet{amine2026fail}, we therefore formulate MPC in the joint state-control space. 


\subsection{State-control invariance}\label{subsec:sci}
As defined in~\citet{amine2026fail}, for every $x \in \mathcal{X}_\infty$, the set of \textit{admissible invariance-preserving inputs} at $x$ is $\mathcal U_\infty(x)\triangleq\{u\in\mathcal U(x):f(x,u)\in\mathcal X_\infty\}$.

Let $z\triangleq\begin{bmatrix}x^\top&u^\top\end{bmatrix}^\top\in\R^{n_x+n_u}$ denote a state-control vector and let $\mathcal Z\triangleq\{z\in\R^{n_x+n_u}:x\in\mathcal X,\ u\in\mathcal U(x)\}$ denote the \textit{joint constraint set}, that is, the set of admissible state-control pairs. Throughout the paper, we assume that $\mathcal Z$ is compact and satisfies $0 \in \interior{\mathcal Z}$.

For a set $Z\subseteq\R^{n_x+n_u}$, the \textit{state projection} $\Pi_x(Z)$ and the \textit{$x$-section} $\mathcal U_Z(x)$ are given by
\begin{equation}\label{eq:proj-section}
\begin{aligned}
 \Pi_x(Z)&\triangleq\{x\in\R^{n_x}:\exists u\in\R^{n_u}\text{ s.t. }\begin{bmatrix}x^\top&u^\top\end{bmatrix}^\top\in Z\},\\
 \mathcal U_Z(x)&\triangleq\{u\in\R^{n_u}:\begin{bmatrix}x^\top&u^\top\end{bmatrix}^\top\in Z\}.
\end{aligned}
\end{equation}
In particular, $\Pi_x(\mathcal Z)=\mathcal X$ and $\mathcal U_{\mathcal Z}(x)=\mathcal U(x)$ for every $x\in\mathcal X$.

A set $\mathcal S\subseteq\mathcal Z$ is a \textit{state-control invariant set} \citep{amine2026fail} (SCI) if, for every $z\in\mathcal S$, there exists $u^+\in\R^{n_u}$ such that $\begin{bmatrix}f(x,u)^\top&(u^+)^\top\end{bmatrix}^\top\in\mathcal S$. The \textit{maximal state-control invariant} (MSCI) set $\mathcal Z_\infty\subseteq\mathcal Z$ is then the SCI set that contains every SCI subset of $\mathcal Z$~\citep{amine2026fail}. Since $\mathcal Z$ is compact and contains the origin, and $f$ is Lipschitz continuous with $f(0,0)=0$, the MSCI $\mathcal Z_\infty$ is nonempty and compact~\citep[Lem.~2]{amine2026fail}. A controller that satisfies $u(k)\in\mathcal U_\infty(x(k))$ for every $x(k)\in\mathcal X_\infty$ ensures that $x(k) \in\mathcal X_\infty$ for all $k \geq 0$~\citep[Lem.~1]{amine2026fail}. We refer to a pair $(x,u)$ with $x\in\mathcal X_\infty$ and $u\in\mathcal U_\infty(x)$ as an \textit{admissible invariance-preserving pair}. By~\citet[Lem.~3]{amine2026fail}, $\mathcal{Z}_\infty$ satisfies $\Pi_x(\mathcal Z_\infty)=\mathcal X_\infty$ and $\mathcal U_{\mathcal Z_\infty}(x)=\mathcal U_\infty(x)$ for all $x\in\mathcal X_\infty$. The next lemma states that every state-control pair in $\mathcal Z_\infty$ induces a next state in $\mathcal{X}_\infty$.
\begin{lemma}[Characterization of the MSCI set]\label{lem:msci-char}
The MSCI set is $\mathcal Z_\infty=\{z\in\mathcal Z:f(x,u)\in\mathcal X_\infty\}$.
\end{lemma}

\subsection{State-control FTOCP}\label{subsec:joint-ftocp}

With a slight abuse of notation, we write $q(z) \triangleq q(x,u)$ and $f(z)\triangleq f(x,u)$, so that $x(k+1)=f(z(k))$ with $z(k)\triangleq\begin{bmatrix}x(k)^\top&u(k)^\top\end{bmatrix}^\top$. For $k\in\{t,\ldots,t+H-1\}$, let $z_{k\mid t}\triangleq\begin{bmatrix}x_{k\mid t}^\top&u_{k\mid t}^\top\end{bmatrix}^\top$ denote the predicted state-control pair at time $k$. The constraints~\eqref{eq:state-mpc-stage} can be rewritten as $z_{k\mid t}\in\mathcal Z$, and the terminal constraint~\eqref{eq:state-mpc-terminal} as $f(z_{t+H-1\mid t})\in\mathcal X_f$, which constrains the last state-control pair in the horizon. Let $\mathcal Z_f\subseteq\mathcal Z$ be a nonempty compact SCI set. The \textit{state-control FTOCP} at time $t$ is
\begin{subequations}\label{eq:mpc}
\begin{align}
V_H^{\mathcal Z_f}(x(t))\triangleq{} &\min_{u_{\cdot\mid t}}\left[\sum_{k=t}^{t+H-1} q(z_{k \mid t})+V(x_{t+H \mid t})\right]\label{eq:mpc-cost}\\
 \text {subject to} \quad & x_{k+1 \mid t}= f\bigl(z_{k \mid t}\bigr), \quad k \in\{t, \ldots, t+H-1\} \label{eq:mpc-dynamics}\\
 &x_{t\mid t}=x(t),\label{eq:mpc-initial}\\
 &z_{k\mid t}\in\mathcal Z,\ \quad k \in\{t, \ldots, t+H-1\},\label{eq:mpc-stage}\\
 &z_{t+H-1\mid t}\in\mathcal Z_f,\label{eq:mpc-terminal}
\end{align}
\end{subequations}
where $V_H^{\mathcal Z_f}(x(t))$, $\mathcal F_H^{\mathcal Z_f}(x)$, $\mathcal F_H^{\mathcal Z_f\star}(x)$ and $\mathcal D_H^{\mathcal Z_f}$ denote the optimal cost, the feasible input sequences, the minimizers and the feasible domain of~\eqref{eq:mpc}, respectively. Since $\mathcal{Z}$ is compact, a minimizer exists whenever~\eqref{eq:mpc} is feasible. The next lemma relates~\eqref{eq:mpc} to the FTOCP~\eqref{eq:state-mpc} when $\mathcal{X}_f =\Pi_x(\mathcal Z_f)$ and shows that the two problems are equivalent when $\mathcal Z_f=\mathcal Z_\infty$.
\begin{lemma}[State-control terminal constraint]\label{lem:sci-terminal}
Let $\mathcal Z_f\subseteq\mathcal Z$ be a nonempty compact SCI set with $\mathcal X_f\triangleq\Pi_x(\mathcal Z_f)$. Then, for every $H\in\Zp$, the following statements hold:
\begin{enumerate}[(i)]
 \item $\mathcal X_f$ is control invariant.
 \item Every feasible input sequence of~\eqref{eq:mpc} is feasible for~\eqref{eq:state-mpc}, and $V_H^{\mathcal X_f}\leq V_H^{\mathcal Z_f}$ on $\mathcal D_H^{\mathcal Z_f}$.
 \item $\mathcal D_H^{\mathcal Z_f}=\mathcal D_{H-1}^{\mathcal X_f}\subseteq\mathcal D_H^{\mathcal X_f}$, where $\mathcal D_0^{\mathcal X_f}\triangleq\mathcal X_f$.
 \item If $\mathcal Z_f=\mathcal Z_\infty$, then $\mathcal F_H^{\mathcal Z_\infty}=\mathcal F_H^{\mathcal X_\infty}$ and $V_H^{\mathcal Z_\infty}=V_H^{\mathcal X_\infty}$ on $\mathcal X_\infty$, and $\mathcal D_H^{\mathcal Z_\infty}=\mathcal D_H^{\mathcal X_\infty}=\mathcal X_\infty$.
\end{enumerate}
\end{lemma}

\subsection{Stage-wise state-control constraints}\label{sec:mpc-mis}

We can also constrain every predicted state-control pair to a compact SCI set $\mathcal S$. The \textit{stage-wise FTOCP} at time $t$ is given by
\begin{equation}\label{eq:z-mpc}
\begin{aligned}
 \bar V_H^{\mathcal S}(x(t))\triangleq\min_{u_{\cdot\mid t}}\ &\sum_{k=t}^{t+H-2} q(z_{k \mid t})+Q(z_{t+H-1 \mid t})\\
 \text{subject to}\ \ &x_{k+1\mid t}= f(z_{k\mid t}),\quad x_{t\mid t}=x(t),\\
 &z_{k\mid t}\in\mathcal S,\quad k\in\{t,\ldots,t+H-1\},
\end{aligned}
\end{equation}
where $Q(z_{t+H-1 \mid t}) \triangleq q(z_{t+H-1\mid t}) + V(x_{t+H \mid t})$ is the optimal Q-function, and $\bar V_H^{\mathcal S}(x(t))$ and $\bar{\mathcal F}_H^{\mathcal S}(x)$ denote the optimal cost and the feasible input sequences. A minimizer exists whenever~\eqref{eq:z-mpc} is feasible, since $\mathcal S$ is compact. Now we show that~\eqref{eq:z-mpc} is equivalent to \eqref{eq:mpc} when $\mathcal S = \mathcal{Z}_f =\mathcal{Z}_\infty$.
\begin{proposition}[Equivalence of the FTOCPs]\label{prop:equivalence}
Consider system~\eqref{eq:dyn} with joint constraint set $\mathcal Z$, assumed to be compact with $0\in\interior{\mathcal Z}$, and let $\mathcal S=\mathcal Z_\infty$ in~\eqref{eq:z-mpc}. Then, for every $H\in\Zp$ and every $x\in\mathcal X$, $\bar{\mathcal F}_H^{\mathcal Z_\infty}(x)=\mathcal F_H^{\mathcal Z_\infty}(x)=\mathcal F_H^{\mathcal X_\infty}(x)$. Hence, the FTOCPs~\eqref{eq:z-mpc}, \eqref{eq:mpc} with $\mathcal Z_f=\mathcal Z_\infty$ and~\eqref{eq:state-mpc} with $\mathcal X_f=\mathcal X_\infty$ have the same feasible domain $\mathcal X_\infty$, optimal cost and minimizers.
\end{proposition}
In light of Proposition~\ref{prop:equivalence}, constraining every predicted pair to $\mathcal Z_\infty$ is not any more conservative than constraining only the last state-control pair to $\mathcal Z_\infty$.

Let $\mathcal K_\infty$ be the class of continuous, strictly increasing and unbounded functions $\alpha:\R_{\geq0}\to\R_{\geq0}$ with $\alpha(0)=0$. To guarantee asymptotic stability, we assume the following.
\begin{assumption}[Stage and terminal costs]\label{assumption:decrease}
The MCI set satisfies $0\in\interior{\mathcal X_\infty}$. There exists $\alpha\in\mathcal K_\infty$ such that $q(x,u)\geq\alpha(\norm{x})$ for every $z\in\mathcal Z$, the terminal cost is continuous and satisfies $V_f(0)=0$ and $V_f(x)>0$ for every $x\in\mathcal X_\infty\setminus\{0\}$, and for every $x\in\mathcal X_\infty$ there exists $v\in\mathcal U_\infty(x)$ such that $V_f(f(x,v))-V_f(x)\leq-q(x,v)$.\hfill\QED
\end{assumption}
Assumption~\ref{assumption:decrease} is the terminal-cost condition of~\citet{mayne2000constrained} with $\mathcal X_f=\mathcal X_\infty$. It requires $V_f$ to be a control Lyapunov function on $\mathcal{X}_\infty$, which holds for the optimal cost-to-go whenever it is finite and continuous on $\mathcal X_\infty$. Hence, a receding horizon controller solving~\eqref{eq:z-mpc} with $\mathcal S=\mathcal Z_\infty$ and $V_f$ in place of $V$ stabilizes the closed-loop system asymptotically with domain of attraction $\mathcal X_\infty$.

\section{State-Control MPC with an Unknown Model}\label{sec:learning}


\subsection{Model mismatch}\label{subsec:mismatch}

With unknown dynamics, we replace $f$ by the nominal model $\hat f$ in the stage-wise FTOCP~\eqref{eq:z-mpc}, and the optimal cost-to-go $V$ by a continuous terminal cost $V_f \geq 0$ with $V_f(0) = 0$. The constraint $z_{t|t}\in \mathcal{S}$ uses the measured state $x_{t|t}$, and its feasibility is independent of $\hat f$. For $k>t$, $z_{k\mid t}$ depends on $\hat f$. Although $z_{t|t}\in \mathcal{S}$ can be enforced at every $x(t) \in \Pi_x(\mathcal{S})$, $z_{k\mid t} \in \mathcal{S}$ for $k>t$ may be infeasible when $\mathcal S$ is not SCI for $\hat f$. We therefore retain a hard constraint on $z_{t|t}$ and soften the remaining constraints~\citep{kerrigan2000soft,scokaert1999feasibility}.

To state the soft constraints, we describe $\mathcal S$ by inequalities as $\mathcal S=\{z\in\R^{n_x+n_u}:c_{\mathcal S}(z)\leq0\}$, where $c_{\mathcal S}:\R^{n_x+n_u}\to\R^{n_{\mathcal S}}$ is a continuous mapping and the inequality holds componentwise. We assume that the set $\{z\in\R^{n_x+n_u}:c_{\mathcal S}(z)\leq\sigma\}$ is bounded for every $\sigma\in\R^{n_{\mathcal S}}$, which holds, for instance, when $\mathcal S$ is a polytope and $c_{\mathcal S}$ is affine. The resulting FTOCP at time $t$ is given by
\begin{subequations}\label{eq:nominal-mpc}
\begin{align}
 \hat V_H^{\mathcal S}(x(t))\triangleq{}&\min_{u_{\cdot\mid t},\,\sigma_{\cdot\mid t}}\ \sum_{k=t}^{t+H-2}q(z_{k\mid t})+\hat Q(z_{t+H-1\mid t})+\rho\sum_{k=t+1}^{t+H-1}\norm{\sigma_{k\mid t}}_1\label{eq:nominal-mpc-cost}\\
 \text{subject to}\quad&x_{k+1\mid t}=\hat f(z_{k\mid t}),\quad k\in\{t,\ldots,t+H-1\},\label{eq:nominal-mpc-dynamics}\\
 &x_{t\mid t}=x(t),\label{eq:nominal-mpc-initial}\\
 &z_{t\mid t}\in\mathcal S,\label{eq:nominal-mpc-hard}\\
 &c_{\mathcal S}(z_{k\mid t})\leq\sigma_{k\mid t},\quad\sigma_{k\mid t}\geq0,\quad k\in\{t+1,\ldots,t+H-1\},\label{eq:nominal-mpc-soft}
\end{align}
\end{subequations}
where $\hat Q(z_{t+H-1\mid t})\triangleq q(z_{t+H-1\mid t})+V_f(x_{t+H\mid t})$, $\sigma_{k\mid t}\in\R^{n_{\mathcal S}}$ is the slack variable of the pair $z_{k\mid t}$, $\sigma_{\cdot\mid t}\triangleq[\sigma_{t+1\mid t},\ldots,\sigma_{t+H-1\mid t}]$, $\rho>0$ is the penalty weight, $\norm{\cdot}_1$ denotes the 1-norm, and $\hat V_H^{\mathcal S}(x(t))$ denotes the optimal cost. We refer to~\eqref{eq:nominal-mpc} as the \textit{nominal FTOCP}.

For every $x(t) \in \Pi_x(\mathcal S)$, a feasible first input exists, and nonnegative slack variables relax the constraints on the remaining predicted pairs. Thus the nominal FTOCP is feasible for every $\hat f$. Under the stated boundedness assumption on $c_{\mathcal S}$, continuity and the slack penalty ensure that a minimizer exists. Let $u^\star_{\cdot\mid t}$ denote a minimizer of the nominal FTOCP~\eqref{eq:nominal-mpc}. Given a state $x(t)\in\Pi_x(\mathcal S)$, we can then apply the first component $u^\star_{t\mid t}$ of $u^\star_{\cdot\mid t}$ to system~\eqref{eq:dyn}. We refer to $z(t)=\begin{bmatrix}x(t)^\top&u(t)^\top\end{bmatrix}^\top$ as the \textit{applied pair}.
\iflocalbound
\else
The next lemma states that the closed-loop system satisfies the constraints for every nominal model.
\fi
\begin{lemma}[Guarantees under model mismatch]\label{lem:mismatch}
Let $\mathcal S\subseteq\mathcal Z$ be a nonempty compact set, and consider the MPC controller derived from~\eqref{eq:nominal-mpc} with any Lipschitz continuous nominal model $\hat f$, horizon $H\in\Zp$ and penalty weight $\rho>0$. Then, the following statements hold:
\begin{enumerate}[(i)]
 \item For every $x(t)\in\Pi_x(\mathcal S)$, the nominal FTOCP~\eqref{eq:nominal-mpc} is feasible and $z(t)\in\mathcal S$.
 \item If $\mathcal S$ is SCI and $x(0)\in\Pi_x(\mathcal S)$, then $x(t)\in\Pi_x(\mathcal S)\subseteq\mathcal X$ and $u(t)\in\mathcal U(x(t))$ for all $t\in\Znp$.
\end{enumerate}
\end{lemma}

Lemma~\ref{lem:mismatch}(ii) shows that, when $\mathcal S$ is SCI for $f$, constraint satisfaction is independent of $\hat f$. The nominal model affects performance and not safety. \iflocalbound\else Convergence to the origin depends on the mismatch between $f$ and $\hat f$. If $\hat f=f$, $\mathcal S=\mathcal Z_\infty$ and the penalty is exact~\citep{kerrigan2000soft}, then the minimizers of~\eqref{eq:nominal-mpc} are those of~\eqref{eq:z-mpc} with $V_f$ in place of $V$. In this case, the closed-loop system is asymptotically stable under Assumption~\ref{assumption:decrease}. \fi If $\mathcal S$ is not SCI, then Lemma~\ref{lem:mismatch}(i) still holds, but the next state $f(z(t))$ may leave $\Pi_x(\mathcal S)$. The largest SCI subset of $\mathcal Z$ is the MSCI $\mathcal Z_\infty$. With $\mathcal S=\mathcal Z_\infty$, the controller is defined on $\Pi_x(\mathcal Z_\infty)=\mathcal X_\infty$ and, by Lemma~\ref{lem:msci-char}, the hard constraint~\eqref{eq:nominal-mpc-hard} excludes only the pairs whose next state leaves $\mathcal X_\infty$. Since $f$ is unknown, $\mathcal Z_\infty$ is unknown as well and has to be learned from data. The results above hold for any nonlinear system. However, to the best of our knowledge, FAIL~\citep{amine2026fail} is the only algorithm that learns an outer approximation of the MSCI from data. FAIL was designed for deterministic linear time-invariant (LTI) systems with polytopic constraints, for which it learns the predecessor constraints exactly~\citep[Lem.~4]{amine2026fail}. We therefore adopt this setting for the remainder of the paper.

\subsection{FAIL-MPC}\label{subsec:fail-mpc}

Consider the discrete-time LTI system
\begin{equation}\label{eq:lti}
 x(k+1)=Ax(k)+Bu(k),\quad x(0)=x_0,\quad\forall k\in\Znp,
\end{equation}
with $A\in\R^{n_x\times n_x}$ and $B\in\R^{n_x\times n_u}$. We write $M\triangleq\begin{bmatrix}A&B\end{bmatrix}$, so that $f(z)=Mz$, and $\hat f(z)=\hat Mz$ with $\hat M\triangleq\begin{bmatrix}\hat A&\hat B\end{bmatrix}$ for the nominal model. The joint constraint set is the polytope
\begin{equation}\label{eq:Z-poly}
 \mathcal Z=\{z\in\R^{n_x+n_u}:H_zz\leq h_z\},
\end{equation}
with $H_z\in\R^{n_{\mathrm c}\times(n_x+n_u)}$ and $h_z\in\R^{n_{\mathrm c}}$.

FAIL~\citep{amine2026fail} maintains a polytope $\mathcal P_\ell\triangleq\{z\in\R^{n_x+n_u}:H_z^\ell z\leq h_z^\ell\}\subseteq\mathcal Z$ indexed by the iteration $\ell\in\Znp$, with $\mathcal P_0\triangleq\mathcal Z$, together with its state projection $\mathcal X_\ell\triangleq\Pi_x(\mathcal P_\ell)=\{x\in\R^{n_x}:H_{\mathrm{proj}}^\ell x\leq g_{\mathrm{proj}}^\ell\}$~\citep{jones2004equality} and its $x$-section $\mathcal U_\ell(x)\triangleq\mathcal U_{\mathcal P_\ell}(x)$. At iteration $\ell\in\Zp$, a controller with $u(t)\in\mathcal U_{\ell-1}(x(t))$ is applied to~\eqref{eq:lti} from $x_0\in\mathcal X_{\ell-1}$ until the first time $t$ at which
\begin{equation}\label{eq:failure-ell}
 z(t)\in\mathcal P_{\ell-1}\quad\text{and}\quad x(t+1)\notin\mathcal X_{\ell-1},
\end{equation}
which we call a \textit{failure with respect to} $\mathcal P_{\ell-1}$ with \textit{failing pair} $z(t)$. For $\ell=1$, the failing pair is a one-step failing state-input pair of Definition~\ref{def:one-step-failure}, since $\mathcal X_0=\mathcal X$. Let $\mathcal J^\ell$ be the set of indices of the constraints of $\mathcal X_{\ell-1}$ violated by $x(t+1)$. For every $j\in\mathcal J^\ell$, FAIL recovers the vector $\hat a_j=M^\top(H_{\mathrm{proj}}^{\ell-1})_j^\top$ by linear regression from $n_x+n_u$ observed transitions with linearly independent state-control pairs~\citep[Lem.~4]{amine2026fail}, and updates $\mathcal P_\ell\triangleq\mathcal P_{\ell-1}\cap\bigcap_{j\in\mathcal J^\ell}\{z\in\R^{n_x+n_u}:\hat a_j^\top z\leq(g_{\mathrm{proj}}^{\ell-1})_j\}$. We refer to the existence of such transitions as the \textit{rank condition}. If the rank condition does not hold, then no halfspace is learned and $\mathcal P_\ell\triangleq\mathcal P_{\ell-1}$. The halfspace learned for $j\in\mathcal J^\ell$ contains the pairs whose next state satisfies the $j$th constraint of $\mathcal X_{\ell-1}$. By~\citet[Lem.~5, Thm.~1(i)]{amine2026fail}, the failing pair satisfies $z(t)\notin\mathcal P_\ell$ whenever a halfspace is learned, and $\mathcal Z_\infty\subseteq\mathcal P_\ell\subseteq\mathcal P_{\ell-1}$ for every $\ell\in\Zp$.

At iteration $\ell$ of FAIL-MPC, we solve the nominal FTOCP~\eqref{eq:nominal-mpc} with $\hat f(z)=\hat Mz$, $\mathcal S=\mathcal P_{\ell-1}$ and $c_{\mathcal S}(z)=H_z^{\ell-1}z-h_z^{\ell-1}$, and apply $u(t)=u^\star_{t\mid t}$. With quadratic stage and terminal costs, \eqref{eq:nominal-mpc} is a convex quadratic program. If $x_0\notin\mathcal X_{\ell-1}$, then $x_0\notin\mathcal X_\infty$ by Theorem~\ref{prop:fail-mpc}(i) below, and no admissible controller satisfies the constraints for all time from $x_0$. Otherwise, the controller runs from $x_0$ for up to $T\in\Zp$ time steps or until a failure with respect to $\mathcal P_{\ell-1}$. Upon failure, $\mathcal P_\ell$ is computed and the system is reset to $x_0$, as permitted by Assumption~\ref{assumption:permissible-failure}. A run of $T$ time steps without failure completes the task. The next theorem states the guarantees of FAIL-MPC.
\begin{theorem}[Guarantees of FAIL-MPC]\label{prop:fail-mpc}
Consider system~\eqref{eq:lti} with constraint set~\eqref{eq:Z-poly}, let Assumption~\ref{assumption:permissible-failure} hold, and apply FAIL-MPC with any nominal model $\hat M$, horizon $H\in\Zp$, penalty weight $\rho>0$ and run length $T\in\Zp$. Then, for every $\ell\in\Zp$, the following statements hold:
\begin{enumerate}[(i)]
 \item $\mathcal Z_\infty\subseteq\mathcal P_\ell\subseteq\mathcal P_{\ell-1}$ and $\mathcal X_\infty\subseteq\mathcal X_\ell\subseteq\mathcal X_{\ell-1}$.
 \item The nominal FTOCP~\eqref{eq:nominal-mpc} is feasible at every $x(t)\in\mathcal X_{\ell-1}$, and $z(t)\in\mathcal P_{\ell-1}$ for all $t$. 
 \item The failure at $\ell$ is not repeated at any later iteration if a halfspace is learned.
 \item If $\mathcal P_{\ell-1}$ is SCI and $x_0\in\mathcal X_{\ell-1}$, then $\mathcal P_{\ell-1}=\mathcal Z_\infty$, $x(t)\in\mathcal X_\infty$ and $u(t)\in\mathcal U(x(t))$ for all $t\geq0$.
\end{enumerate}
\end{theorem}

Theorem~\ref{prop:fail-mpc} addresses Problem~\ref{prob:main}. Claim (iii) gives objective (i) whenever a halfspace is learned. Claim (i) gives objective (ii), since $\mathcal Z_\infty$ is the set of admissible invariance-preserving pairs. Claim (iv) gives objective (iii) once $\mathcal P_{\ell-1}$ is SCI. We do not establish that $\mathcal P_{\ell-1}$ becomes SCI after finitely many iterations. FAIL-MPC can complete the task before $\mathcal P_{\ell-1}$ is SCI, as in Section~\ref{subsec:results-mismatch}. If the rank condition does not hold when a failure occurs, then no halfspace is learned and the failure recurs in the next run. In this case, we apply $u(t)=u^\star_{t\mid t}+\delta(t)$ with a perturbation $\delta(t)$ such that $u(t)\in\mathcal U_{\ell-1}(x(t))$, which preserves (i)--(iv), since their proofs use only $z(t)\in\mathcal P_{\ell-1}$.

\section{Numerical Results}\label{sec:results}

To validate the proposed framework, we conduct numerical experiments on the discrete-time LTI system~\eqref{eq:lti} with $A=\begin{bmatrix}1&1\\0&1\end{bmatrix}$, $B=\begin{bmatrix}0\\1\end{bmatrix}$, $x=\begin{bmatrix}x_1&x_2\end{bmatrix}^\top$. The state and input are constrained to $|x_1|\leq5$, $|x_2|\leq5$ and $|u|\leq0.5$, so $\mathcal Z$ is a box constraint with $n_{\mathrm c}=6$ constraints. For all experiments, we use $q(x,u)=x^\top Qx+u^\top Ru$ and $V_f(x)=x^\top Px$ with $Q=I_2$, $R=100$, $P=Q$, $T=80$, and $x_0=\begin{bmatrix}4&-2.75\end{bmatrix}^\top$, which lies on the boundary of the MCI for this system. The matrices $A$ and $B$ of the plant are unknown to FAIL-MPC and are used only to simulate the system and to compute $\mathcal Z_\infty$ and $\mathcal X_\infty$ for comparison. FAIL-MPC fails at iteration $\ell$ as defined in~\eqref{eq:failure-ell}, that is, when the next state leaves $\mathcal X_{\ell-1}\subseteq\mathcal X$. Its FTOCP remains feasible by Theorem~\ref{prop:fail-mpc}(ii). Every other controller fails when its FTOCP is infeasible or when the next state leaves $\mathcal X$.

\subsection{Equivalence of the FTOCPs using the dynamics}\label{subsec:results-equivalence}

\newlength{\savedparindent}\setlength{\savedparindent}{\parindent}
\noindent
\begin{minipage}[t]{0.66\linewidth}
\setlength{\parindent}{\savedparindent}
\noindent We first validate Proposition~\ref{prop:equivalence} using the dynamics $M$. We compare the FTOCP~\eqref{eq:state-mpc} with $\mathcal X_f=\mathcal X_\infty$, the FTOCP~\eqref{eq:mpc} with $\mathcal Z_f=\mathcal Z_\infty$ and the FTOCP~\eqref{eq:z-mpc} with $\mathcal S=\mathcal Z_\infty$, all with the terminal cost $V_f$ in place of $V$. Each controller is applied for $T$ time steps from $x_0$ and from $5$ random initial states sampled uniformly from $\mathcal X_\infty$, for $H\in\{1,2,3,5,8\}$.

The three controllers generate the same closed-loop trajectory from every initial state and for every horizon, which confirms Proposition~\ref{prop:equivalence}. The closed-loop trajectories for $H=5$ are shown in Figure~\ref{fig:equivalence}. The three FTOCPs are solved in $10.8$, $10.7$ and $11.1$ ms on average, respectively.
\end{minipage}\hfill
\begin{minipage}[t]{0.3\linewidth}
 \vspace{-9pt}
 \centering
 \includegraphics[width=\linewidth]{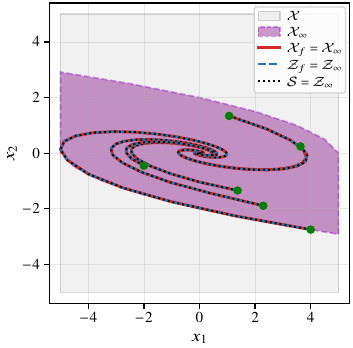}
 \makeatletter\def\@captype{figure}\makeatother
 \vspace{-28pt}
 \caption{Closed-loop trajectories for $H=5$.}
 \label{fig:equivalence}
\end{minipage}
\vspace{-8pt}

\subsection{FAIL-MPC under a nominal model}\label{subsec:results-mismatch}

We now validate Theorem~\ref{prop:fail-mpc} using $\hat M$ with $\hat A=\begin{bmatrix}0.9&1\\0 & 0.9\end{bmatrix}$, $\hat B=\begin{bmatrix}0\\0.9\end{bmatrix}$, and we denote by $\hat{\mathcal X}_\infty$ and $\hat{\mathcal Z}_\infty$ the MCI and the MSCI of the nominal model. We use $H=5$ and run FAIL-MPC with $\rho=10^4$ until a trajectory of $T$ time steps completes without failure. We denote by $\mathcal P_L$ the polytope at the last iteration and by $\mathcal X_L$ its state projection. We tested FAIL-MPC against FTOCPs~\eqref{eq:state-mpc} and~\eqref{eq:mpc} with the same nominal model, first with the nominal sets and then with the learned sets.

\begin{figure}[!ht]
 \centering
 \subfigure{\label{fig:fail-mpc-iterations}%
  \includegraphics[width=0.32\linewidth]{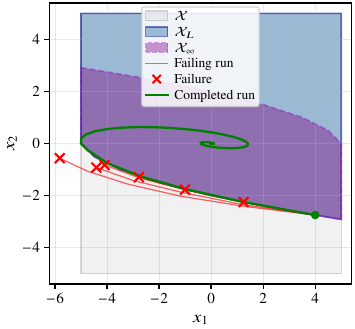}}%
 \hfill
 \subfigure{\label{fig:nominal-sets}%
  \includegraphics[width=0.32\linewidth]{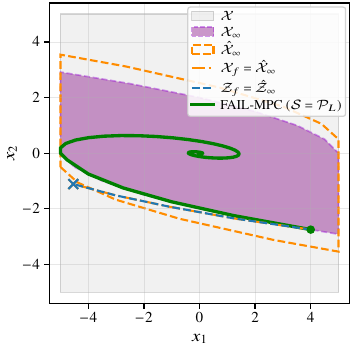}}%
 \hfill
 \subfigure{\label{fig:learned-sets}%
  \includegraphics[width=0.32\linewidth]{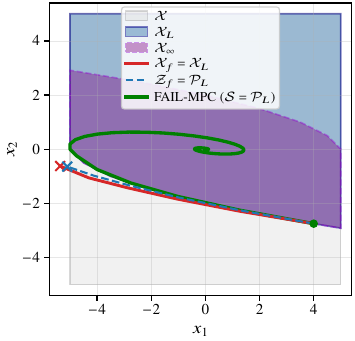}}
 \caption{Closed-loop trajectories from $x_0$ with nominal model $\hat M$. (a) Iterations of FAIL-MPC. (b) Final iteration of FAIL-MPC and FTOCPs~\eqref{eq:state-mpc} and~\eqref{eq:mpc} with nominal sets $\hat{\mathcal X}_\infty$ and $\hat{\mathcal Z}_\infty$. (c) Same comparison with learned sets $\mathcal X_L$ and $\mathcal P_L$.}
 \label{fig:fail-mpc}
\end{figure}

\textbf{FAIL-MPC iterations.} FAIL-MPC fails $6$ times from $x_0$, learns $6$ halfspaces, and completes the task at iteration $7$, as shown in Figure~\ref{fig:fail-mpc-iterations}. For every iteration $\ell$, we validate that $\mathcal Z_\infty\subseteq\mathcal P_\ell$ and that no failing pair is applied at a later iteration, which confirms Theorem~\ref{prop:fail-mpc}(i) and (iii).

\textbf{Nominal sets.} With $\mathcal X_f=\hat{\mathcal X}_\infty$ and $\mathcal Z_f=\hat{\mathcal Z}_\infty$, the FTOCPs~\eqref{eq:state-mpc} and~\eqref{eq:mpc} fail at time step $4$, as shown in Figure~\ref{fig:nominal-sets}, since the sets of the nominal model are not invariant for the plant.

\textbf{Learned sets.} With $\mathcal X_f=\mathcal X_L$ and $\mathcal Z_f=\mathcal P_L$, the FTOCPs~\eqref{eq:state-mpc} and~\eqref{eq:mpc} drive the state out of $\mathcal X$ at time step $5$, as shown in Figure~\ref{fig:learned-sets}, since their terminal constraints are imposed on the predictions of the nominal model. FAIL-MPC completes the task with the same sets, since the hard constraint of the nominal FTOCP~\eqref{eq:nominal-mpc} is imposed only on the applied pair.

\section{Conclusion}\label{sec:conclusion}

In this paper, we developed FAIL-MPC, a model predictive controller that learns its constraints from failures. We formulated MPC in the joint state-control space and proved that constraining the predicted state-control pairs to the MSCI set, at the end of the horizon or at every time step, is equivalent to state-space MPC with the MCI set as the terminal set, for every horizon length. We then proved that the stage-wise formulation ensures that the closed-loop system satisfies the constraints for any nominal model whenever the constraint set is SCI. Building on this property, we combined the state-control MPC with FAIL for deterministic LTI systems with polytopic constraints. The resulting iterative controller never excludes an admissible invariance-preserving pair, does not repeat a learned failure, and satisfies the constraints for all time once the learned polytope is SCI. Future research will focus on extending the framework to LTI systems with Gaussian noise.

\subsection*{Generative AI Use}
Generative AI tools were used to improve the syntax and grammar of the manuscript. The authors verified all AI-assisted content and take responsibility for the final content of the paper.

\bibliography{FAIL_MPC_references}

\newpage
\appendix
\section{Proofs}\label{app:proofs}
\subsection{Proof of Lemma~\ref{lem:msci-char}}\label{app:msci-char}
\begin{proof}
($\subseteq$) Let $z\in\mathcal Z_\infty$. Then $z\in\mathcal Z$. Since $\mathcal Z_\infty$ is SCI, there exists $u^+\in\R^{n_u}$ such that $\begin{bmatrix}f(x,u)^\top&(u^+)^\top\end{bmatrix}^\top\in\mathcal Z_\infty$. Hence, $f(x,u)\in\Pi_x(\mathcal Z_\infty)=\mathcal X_\infty$ by~\citet[Lem.~3]{amine2026fail}.

($\supseteq$) Let $\mathcal C\triangleq\{z\in\mathcal Z:f(x,u)\in\mathcal X_\infty\}$ and $z\in\mathcal C$. Since $x^+\triangleq f(x,u)\in\mathcal X_\infty$ and $\mathcal X_\infty$ is control invariant, there exists $u^+\in\mathcal U(x^+)$ with $f(x^+,u^+)\in\mathcal X_\infty$, so that $z^+\triangleq\begin{bmatrix}(x^+)^\top&(u^+)^\top\end{bmatrix}^\top\in\mathcal Z$ and $z^+\in\mathcal C$. Hence, $\mathcal C\subseteq\mathcal Z$ is SCI, and $\mathcal C\subseteq\mathcal Z_\infty$ by maximality.
\end{proof}

\subsection{Proof of Lemma~\ref{lem:sci-terminal}}\label{app:sci-terminal}
\begin{proof}
We prove the claims separately.

\textit{(i).} Let $x\in\mathcal X_f$. By~\eqref{eq:proj-section}, there exists $u$ such that $z\in\mathcal Z_f\subseteq\mathcal Z$, so that $u\in\mathcal U(x)$, and since $\mathcal Z_f$ is SCI, $f(x,u)\in\Pi_x(\mathcal Z_f)=\mathcal X_f$. As $\mathcal X_f\subseteq\Pi_x(\mathcal Z)=\mathcal X$, the set $\mathcal X_f$ is control invariant.

\textit{(ii).} The constraints~\eqref{eq:mpc-dynamics}, \eqref{eq:mpc-initial} and~\eqref{eq:mpc-stage} coincide with~\eqref{eq:state-mpc-dynamics}, \eqref{eq:state-mpc-initial} and~\eqref{eq:state-mpc-stage}, and~\eqref{eq:mpc-terminal} implies $x_{t+H\mid t}=f(z_{t+H-1\mid t})\in\mathcal X_f$ by the argument of (i). The costs coincide, and~\eqref{eq:state-mpc} minimizes over a set of input sequences that contains the feasible set of~\eqref{eq:mpc}.

\textit{(iii).} For $H=1$, \eqref{eq:mpc} is feasible at $x$ if and only if $\mathcal U_{\mathcal Z_f}(x)\neq\varnothing$, that is, $x\in\mathcal X_f$. For $H\geq2$, the first $H-1$ inputs of a feasible sequence for~\eqref{eq:mpc} are feasible for~\eqref{eq:state-mpc} with horizon $H-1$, since $x_{t+H-1\mid t}\in\mathcal X_f$, and a feasible sequence for~\eqref{eq:state-mpc} with horizon $H-1$ is completed by any $u_{t+H-1\mid t}\in\mathcal U_{\mathcal Z_f}(x_{t+H-1\mid t})\neq\varnothing$ to a feasible sequence for~\eqref{eq:mpc}. The inclusion follows from (i), since a feasible sequence for~\eqref{eq:state-mpc} with horizon $H-1$ can be extended by an input that keeps the state in $\mathcal X_f$.

\textit{(iv).} By Lemma~\ref{lem:msci-char}, $z_{t+H-1\mid t}\in\mathcal Z_\infty$ if and only if $z_{t+H-1\mid t}\in\mathcal Z$ and $x_{t+H\mid t}=f(z_{t+H-1\mid t})\in\mathcal X_\infty$, so that~\eqref{eq:mpc-stage} at $k=t+H-1$ together with~\eqref{eq:mpc-terminal} is equivalent to~\eqref{eq:state-mpc-stage} at $k=t+H-1$ together with~\eqref{eq:state-mpc-terminal} with $\mathcal X_f=\mathcal X_\infty$. The remaining constraints and the cost coincide, so that the two FTOCPs have the same feasible input sequences and the same optimal cost. Moreover, \eqref{eq:mpc-terminal} gives $z_{t+H-1\mid t}\in\mathcal Z_\infty$ and, if $z_{k+1\mid t}\in\mathcal Z_\infty$ for some $k\in\{t,\ldots,t+H-2\}$, then $f(z_{k\mid t})=x_{k+1\mid t}\in\Pi_x(\mathcal Z_\infty)=\mathcal X_\infty$ and $z_{k\mid t}\in\mathcal Z$ by~\eqref{eq:mpc-stage}, so that $z_{k\mid t}\in\mathcal Z_\infty$ by Lemma~\ref{lem:msci-char}. By backward induction, every feasible input sequence satisfies $z_{k\mid t}\in\mathcal Z_\infty$ for all $k\in\{t,\ldots,t+H-1\}$. Hence, $\mathcal D_H^{\mathcal Z_\infty}=\mathcal D_H^{\mathcal X_\infty}\subseteq\Pi_x(\mathcal Z_\infty)=\mathcal X_\infty$. Conversely, for $x\in\Pi_x(\mathcal Z_\infty)$, the state-control invariance of $\mathcal Z_\infty$ yields, recursively, inputs $u_{t\mid t},\ldots,u_{t+H-1\mid t}$ with $z_{k\mid t}\in\mathcal Z_\infty$ for all $k$, which form a feasible sequence for~\eqref{eq:mpc}.
\end{proof}

\subsection{Proof of Proposition~\ref{prop:equivalence}}\label{app:equivalence}
\begin{proof}
Let $x\in\mathcal X$. Since $\mathcal Z_\infty\subseteq\mathcal Z$, every $u_{\cdot\mid t}\in\bar{\mathcal F}_H^{\mathcal Z_\infty}(x)$ satisfies~\eqref{eq:mpc-stage} and~\eqref{eq:mpc-terminal} with $\mathcal Z_f=\mathcal Z_\infty$, so that $\bar{\mathcal F}_H^{\mathcal Z_\infty}(x)\subseteq\mathcal F_H^{\mathcal Z_\infty}(x)$. Conversely, every $u_{\cdot\mid t}\in\mathcal F_H^{\mathcal Z_\infty}(x)$ satisfies $z_{k\mid t}\in\mathcal Z_\infty$ for all $k\in\{t,\ldots,t+H-1\}$ by the proof of Lemma~\ref{lem:sci-terminal}(iv), so that $\mathcal F_H^{\mathcal Z_\infty}(x)\subseteq\bar{\mathcal F}_H^{\mathcal Z_\infty}(x)$, and $\mathcal F_H^{\mathcal Z_\infty}(x)=\mathcal F_H^{\mathcal X_\infty}(x)$ by Lemma~\ref{lem:sci-terminal}(iv). The three FTOCPs minimize the same cost $J_H(x,\cdot)$ over the same set of input sequences, so they have the same optimal values and minimizers. Since the feasible input sequences are the same for every $x\in\mathcal X$, the feasible domains coincide, and $\mathcal D_H^{\mathcal X_\infty}=\mathcal X_\infty$ by Lemma~\ref{lem:sci-terminal}(iv).
\end{proof}

\subsection{Proof of Lemma~\ref{lem:mismatch}}\label{app:mismatch}
\begin{proof}
We prove the claims separately.

\textit{(i).} Let $x(t)\in\Pi_x(\mathcal S)$. By~\eqref{eq:proj-section}, $\mathcal U_{\mathcal S}(x(t))\neq\varnothing$. Every input sequence with $u_{t\mid t}\in\mathcal U_{\mathcal S}(x(t))$ satisfies~\eqref{eq:nominal-mpc-hard}, and it satisfies~\eqref{eq:nominal-mpc-soft} with the slack variables $\sigma_{k\mid t}=\max\{0,c_{\mathcal S}(z_{k\mid t})\}$, where the maximum is taken componentwise. Hence, \eqref{eq:nominal-mpc} is feasible. Let $\gamma$ denote the cost of such a feasible solution. Every feasible solution with cost at most $\gamma$ satisfies $\norm{\sigma_{k\mid t}}_1\leq\gamma/\rho$, so that its pairs $z_{k\mid t}$ with $k>t$ lie in a bounded set by the assumption on $c_{\mathcal S}$. Since $\mathcal U_{\mathcal S}(x(t))$ is compact and the cost and the constraints of~\eqref{eq:nominal-mpc} are continuous, a minimizer exists. By~\eqref{eq:nominal-mpc-initial} and~\eqref{eq:nominal-mpc-hard}, the applied pair satisfies $z(t)=z^\star_{t\mid t}\in\mathcal S$.

\textit{(ii).} Suppose that $x(t)\in\Pi_x(\mathcal S)$ for some $t\in\Znp$. By (i), $z(t)\in\mathcal S\subseteq\mathcal Z$, so that $x(t)\in\mathcal X$ and $u(t)\in\mathcal U(x(t))$. Since $\mathcal S$ is SCI, $x(t+1)=f(z(t))\in\Pi_x(\mathcal S)$. The claim follows by induction from $x(0)\in\Pi_x(\mathcal S)$.
\end{proof}

\subsection{Proof of Theorem~\ref{prop:fail-mpc}}\label{app:fail-mpc}
\begin{proof}
Claim (i) is~\citet[Thm.~1(i)]{amine2026fail}, since $\mathcal P_0=\mathcal Z$ and $\mathcal P_\ell$ results from the update of FAIL applied once for every $j\in\mathcal J^\ell$. The second chain follows by projection. Claim (ii) is Lemma~\ref{lem:mismatch}(i) with $\mathcal S=\mathcal P_{\ell-1}$, which is a nonempty compact subset of $\mathcal Z$ by (i). For (iii), the failing pair satisfies $z(t)\notin\mathcal P_\ell\supseteq\mathcal P_m$ for every $m\geq\ell$ by~\citet[Lem.~5]{amine2026fail} and (i), whereas every pair applied at iteration $m+1$ lies in $\mathcal P_m$ by (ii). For (iv), if $\mathcal P_{\ell-1}$ is SCI, then $\mathcal P_{\ell-1}\subseteq\mathcal Z_\infty$ by maximality, and (i) gives equality, so that $\mathcal X_{\ell-1}=\mathcal X_\infty$. The claim follows from Lemma~\ref{lem:mismatch}(ii) with $\mathcal S=\mathcal Z_\infty$. Since $x(t+1)\in\mathcal X_{\ell-1}$ for all $t$, no failure~\eqref{eq:failure-ell} occurs.
\end{proof}

\end{document}